# Subterahertz collective dynamics of zigzag polar vortices simulated under isotropic and anisotropic gradient energy

Jiaxuan Wu, Yujie Zhu, Paul G. Evans, and Jia-Mian Hu[*]

*Department of Materials Science and Engineering, University of Wisconsin-Madison, Madison, WI, 53706, USA*

## Abstract

The polarization gradient energy in ferroelectric materials is intrinsically anisotropic and should influence both the equilibrium polarization distribution and dynamics of topological polar textures. However, existing computational models often parameterize the gradient energy with a single coefficient. Here we use dynamical phase-field simulations and X-ray diffraction pattern calculations to investigate the effect of the anisotropy of gradient energy coefficients on the collective dynamics of zigzag-type polar vortices in $PbTiO_3/SrTiO_3$ superlattices. By simulating an ultrafast terahertz-pump X-ray-probe experiment, we computationally discover an emergent subterahertz collective mode characterized by a picosecond, repeated reversal of dynamic polarization at the vortex cores. Varying the gradient energy coefficient causes minor changes in equilibrium polarization profiles and the corresponding X-ray diffraction pattern but leads to substantial modulation of the frequency of this collective mode. The frequency shift is apparent in the frequency spectrum of the temporal evolution of the X-ray intensity of the polar vortex satellite peaks. Detailed analyses attribute this frequency shift mainly to the modulation of the depolarization field and the effective electric field from gradient energy. Our results indicate that determining and employing the full gradient energy coefficient tensor is critical to understanding and predicting the collective dynamics of topological polar textures.

*E-mail: jhu238@wisc.edu

# 1.Introduction

Ferroelectric/dielectric superlattices have emerged as a platform for stabilizing unconventional polar structures underpinning a wide variety of emergent functionalities and phenomena [1–4]. In ferroelectric thin films, superlattices, and nanoparticles, the competing electrostatic, elastic, Landau, and polarization-gradient energies can lead to the formation of polar flux closures [5, 6], polar vortices [7, 8], vortex-antivortex arrays [9], polar skyrmions [10, 11], merons [11, 12], dipolar waves [13, 14], labyrinthine states [15, 16], polar Bloch points [17], and hopfions [18]. One of the most well-studied systems is the strained $PbTiO_3/SrTiO_3$ (PTO/STO) superlattice film [7, 9]. The structural and topological features of these polar textures have been characterized using scanning transmission electron microscopy (STEM) [7, 10, 12, 19], including four-dimensional STEM for mapping polarization and local chirality [11], and resonant X-ray scattering with circular-dichroism analysis for probing structural chirality [20, 21]. Ferroelectric domain responses and lattice vibrations have been investigated using scanning microwave impedance microscopy [22], ultraviolet Raman spectroscopy [23], and far-infrared/terahertz (THz) spectroscopy [24]. In PTO/STO superlattices, the dielectric response of polar vortex lattices has been measured using transmission THz time-domain spectroscopy [25], while collective dynamics of polar textures have been resolved using THz-pump femtosecond X-ray diffraction [26–28], optical-pump time-resolved X-ray diffraction [29, 30], and THz-field-induced second-harmonic generation [27, 31]. Unconventional collective modes unique to polar vortices [26] and polar skyrmions [28, 31] have been discovered.

The phase-field model [7, 9, 19, 25, 32–36] and dynamical phase-field model (DPFM) [26–31, 37, 38] have been extensively used to predict the thermodynamic stability and collective dynamics of the topological polar structures in PTO/STO superlattices [7, 9, 19, 25–31, 34–36]. Within the Landau-Ginzburg-Devonshire (LGD) based thermodynamic framework, a phase-field model of ferroelectrics employs density-based thermodynamic variables defined over discretized cells [32, 33]. In the present model, each simulation cell has dimensions comparable to a perovskite unit cell. For example, the lattice polarization represents the electric dipole moment per cell volume, while mechanical strain describes the relative deformation of a finite simulation cell. These density-based descriptions align well with the observables in many microscopy and spectroscopy techniques. STEM determines polarization maps through measuring local dipole density from ionic displacements averaged over a projected column or probe volume [7, 19]. X-ray diffraction measures strain and lattice modulation over finite scattering volumes [39]. Raman, infrared, THz, or microwave spectroscopies detect volume-sampled phonon and dielectric responses rather than quantities assigned to individual atoms [22–24].

In many studies of phase-field modeling for ferroelectric materials, especially for the PTO/STO superlattices, the calculation of polarization gradient energy has been simplified by using isotropic gradient energy coefficients [7, 9, 19, 25–31, 34–36] (see detailed discussion in Sec. 2). Although this approximation gives a physically reasonable estimate of the domain-wall width and the gradient energy density [40, 41], it fails to capture the intrinsic anisotropy of the gradient energy. Microscopically, the gradient energy anisotropy arises from the unit-cell-scale spatial variations of polarization and the associated soft-mode amplitudes and ionic displacements [42], which perturb both short-range chemical-bonding interactions and long-range dipole-dipole interactions [43, 44] along different crystallographic axes of a ferroelectric material. For example, ferroelectrics with a cubic parent paraelectric phase (e.g., both PTO and STO) possess three independent gradient energy coefficients, using Voigt notation for the fourth-rank gradient energy tensor, $G_{11}$, $G_{44}$, and $G_{12}$ [40, 45], which control longitudinal, transverse, and mixed-component polarization gradients and thereby influence long-wavelength optical-phonon dispersion [40]. In fact, the magnitude of $G_{11}$ is over 25 times of $G_{12}$ and $G_{44}$ in $BaTiO_3$ [40].

Although the intrinsic anisotropy of these gradient energy coefficients is well recognized and the magnitudes of these coefficients strongly influence the dispersion relation of optical phonons [46, 47], efforts to quantify the full tensor have remained scarce [40, 48]. In topological polar textures featuring large-magnitude variation and/or large-angle rotation of the polarization vector within a few unit cells, the polarization gradient energy would be large. The temporal variation of such gradient energy should provide a strong, anisotropic, and localized restoring force for the oscillation of local polarization. Despite this expectation, the effects of the anisotropic gradient energy tensor on the collective dynamics of topological polar textures have not yet been studied.

In this article, we computationally study how anisotropic gradient energy coefficients affect the real-space polarization distributions of topological polar textures and their diffraction patterns at the equilibrium state and upon excitation by an ultrafast THz pulse. Section 2 presents the details of the DPFM, the analytical model for calculating the optical phonon dispersion relation within the LGD framework, and the calculation of the X-ray diffraction pattern from the outputs of DPFM simulations. Section 3 starts with bulk PTO crystal as an illustrative example and establishes correlations between the anisotropic polarization gradient energy tensor and the optical phonon dispersion relation in three-dimensional (3D) wavevector space. We then use DPFM to study the effect of the gradient energy coefficients on the collective dynamics of the zigzag polar vortices in a PTO/STO superlattice film grown on a $SrRuO_3$ (SRO)-coated $DyScO_3$ (DSO) substrate. We first keep the gradient energy isotropic using the same isotropic gradient-energy form as previous DPFM of PTO/STO superlattices [26–31]. The simulation results reveal an emergent sub-THz collective mode, which is characterized by a picosecond (ps) reversal of dynamical polarization that occurs predominantly in the polar vortex core regions. This mode is distinct from the recently reported vortexon mode [26]. We further demonstrate that an increase in the longitudinal gradient coefficient $G_{11}$ noticeably softens the frequency of this emergent collective mode, as evidenced by the time-resolved X-ray diffraction intensity calculation. A conclusion is provided in Sec. 4.

## 2. Methods

### 2.1. Dynamical phase-field model

In a dynamical phase-field model (DPFM), the temporal evolution of the local lattice polarization $P_i$ [49] is governed by [37, 50],

$$\mu_{ij}\frac{\partial^2 P_j}{\partial t^2} + \gamma_{ij}\frac{\partial P_j}{\partial t} = -\frac{\delta F_{\text{tot}}}{\delta P_i}. \tag{1}$$

Here, $\mu_{ij}$ is the mass coefficient tensor and $\gamma_{ij}$ is the phenomenological damping coefficient tensor. Mathematical expressions and physical meaning of both tensors are provided in [46], and the temperature dependence of effective polarization inertia and damping is examined in a recent study of PTO [51]. For simplicity, we take both $\mu_{ij}(\equiv \mu)$ and $\gamma_{ij}$ $(\equiv \gamma)$ as scalars for PTO and STO.

The total free energy is expressed as $F_{\text{tot}} = \int (f^{\text{CM}} + f_{\text{grad}})dV$, where $f^{\text{CM}}$ is the chemo-mechanical free energy density [38, 52] of a local unit volume (e.g., a single simulation cell) with spatially uniform physical quantities. $f^{\text{CM}}$ is the sum of the Landau free energy density $f_{\text{Landau}}$, the electrostatic energy density $f_{\text{elec}}$, and the elastic energy density $f_{\text{elast}}$. Detailed expressions of $f_{\text{Landau}}$, $f_{\text{elec}}$, and $f_{\text{elast}}$ are provided in [52]. For the present PTO/STO superlattice grown on an SRO layer on a DSO substrate, $f_{\text{Landau}}$, $f_{\text{elec}}$, $f_{\text{elast}}$, and $f_{\text{grad}}$ are all phase-dependent with material-specific material parameters. The gradient energy density is $f_{\text{grad}}=\frac{1}{2}G_{ijkl}P_{i,j}P_{k,l}$ [32], where $P_{i,j} \equiv \partial P_i/\partial x_j$. The gradient energy coefficient tensor $G_{ijkl}$ can be determined by calculating the dispersion relation of optical phonons in the framework of LGD theory (see Sec. 2.2) and comparing the calculation to the dispersion relation obtained from inelastic neutron scattering measurements [53] or first-principles density functional perturbation theory (DFPT) calculations [54–57]. For ferroelectrics with a cubic parent paraelectric phase, $f_{\text{grad}}$ can be expanded into [40, 46],

$$
\begin{aligned}
f_{\text{grad}} = {} & \frac{1}{2}G_{11}\left(P_{1,1}^2 + P_{2,2}^2 + P_{3,3}^2\right) + G_{12}\left(P_{1,1}P_{2,2} + P_{2,2}P_{3,3} + P_{1,1}P_{3,3}\right) \\
& + \frac{1}{2}G_{44}\left[\left(P_{1,2} + P_{2,1}\right)^2 + \left(P_{2,3} + P_{3,2}\right)^2 + \left(P_{1,3} + P_{3,1}\right)^2\right],
\end{aligned}
\tag{2}
$$

where Voigt notation is used for $G_{ijkl}$. Other expressions of $f_{\text{grad}}$ include a $G'_{44}$ term [45, 58–60],

$$
\begin{aligned}
f_{\text{grad}} = {} & \frac{1}{2}G_{11}\left(P_{1,1}^2 + P_{2,2}^2 + P_{3,3}^2\right) + G_{12}\left(P_{1,1}P_{2,2} + P_{2,2}P_{3,3} + P_{1,1}P_{3,3}\right) \\
& + \frac{1}{2}G_{44}\left[\left(P_{1,2} + P_{2,1}\right)^2 + \left(P_{2,3} + P_{3,2}\right)^2 + \left(P_{1,3} + P_{3,1}\right)^2\right] \\
& + \frac{1}{2}G'_{44}\left[\left(P_{1,2} - P_{2,1}\right)^2 + \left(P_{2,3} - P_{3,2}\right)^2 + \left(P_{1,3} - P_{3,1}\right)^2\right].
\end{aligned}
\tag{3}
$$

If letting $G_{11} = G_{44} = G_0$ and $G_{12} = -G_0$ in Eq. (2) (e.g., in [61, 62]) or setting $G_{11} = 2G_{44} = 2G'_{44} = G_0$ and $G_{12} = 0$ in Eq. (3), Eq. (3) reduces directly, and Eq. (2) is equivalent up to a divergence term [40], to the isotropic form of $f_{\text{grad}} = \frac{1}{2}G_0(\nabla\mathbf{P})^2$. For Eq. (2), this equivalence requires boundary conditions that eliminate the corresponding boundary contribution to the volume-integrated free energy. This isotropic approximation has been used in phase-field [7, 9, 19, 25, 34–36, 61] and dynamical phase-field simulations [26–31] of PTO/STO superlattices.

The dynamics of local total strain $\varepsilon_{ij}$ is governed by the elastodynamic equation [29, 63],

$$
\rho\frac{\partial^2 u_i}{\partial t^2} = \nabla \cdot \left(\sigma_{ij} + \beta\frac{\partial \sigma_{ij}}{\partial t}\right), \tag{4}
$$

where $\rho$ is the material-specific mass density, $\beta$ is the stiffness damping coefficient, $u_i$ ($i = 1, 2, 3$) is the local mechanical displacement, and $\sigma_{ij} = c_{ijkl}(\varepsilon_{kl} - \varepsilon_{kl}^0)$ is the local stress. $c_{ijkl}$ is the material-specific elastic stiffness tensor, $\varepsilon_{ij} = \frac{1}{2}(\frac{\partial u_i}{\partial x_j} + \frac{\partial u_j}{\partial x_i})$ is the local total strain, and $\varepsilon_{ij}^0 = Q_{ijkl}P_kP_l$ is the spontaneous eigenstrain describing the mechanical deformation of the system (with respect to a reference state with $P_i=0$) under zero stress and a fixed temperature.

The $(PTO)_{16}/(STO)_{16}$ superlattice, where the subscript “16” indicates the number of unit cells for the PTO or STO layer, respectively, is simulated using discretized cells of $N_1\Delta x_1 \times N_2\Delta x_2 \times N_3\Delta x_3$, with a cell size of $\Delta x_1 = \Delta x_2 = \Delta x_3 = 0.4$ nm and $(N_1, N_2, N_3)=(128, 1, 306)$. The thicknesses of the DSO substrate, SRO electrode, $[(PTO)_{16}/(STO)_{16}]_8$ film, and air are $(20\Delta x_3)$, $(10\Delta x_3)$, $(256\Delta x_3)$, and $(20\Delta x_3)$, respectively, incorporating eight repeating units of $(PTO)_{16}/(STO)_{16}$ (PTO/STO hereafter). Along $x_3$, continuity boundary conditions are applied to both the mechanical displacement and stress at all the heterointerfaces [63]. A stress-free condition at the top surface of the PTO/STO film is imposed by setting $c_{ijkl}$ to zero in the air region. The Neumann boundary condition is applied to the lattice polarization $P_i$ at both the top surface of the PTO/STO film as well as its interface with the SRO bottom electrode, i.e., $\partial P_i/\partial x_3=0$ [63]. An absorption boundary condition for the mechanical displacement, $\frac{\partial u_i}{\partial z} = -\frac{1}{v}\frac{\partial u_i}{\partial t}$ ($i$ = 1, 2, 3), is applied to the bottom surface of the DSO substrate to minimize elastic wave reflection [29]. Here, $v$ is the transverse sound velocity for $u_1$ and $u_2$, and the longitudinal sound velocity for $u_3$. In-plane periodic boundary conditions are applied to all physical quantities at the lateral surfaces in the $x_1$ and $x_2$ directions. The temperature $T$ is set to 298 K in all the simulations.

Evolving the coupled lattice polarization $P_i$ and mechanical displacement $u_i$ from an initial condition (at which $t=0$) to equilibrium allows for obtaining the equilibrium spatial distributions of $P_i$ and $u_i$ in the PTO/STO superlattice. The distributions were determined by numerically solving the coupled set of equations consisting of Eqs. (1, 4) and the electrostatic equilibrium equation, $\nabla \cdot D_i = 0$, where $D_i$ is the electric displacement [64]. The numerical solution of these coupled partial differential equations requires the boundary conditions described above, as well as the initial distributions of all relevant physical quantities described below.

To simulate the formation of the polar vortices, we employ a prescribed distribution of lattice polarization in the PTO layers, $P_i(t=0)$, which aligns along the $x_3$ (i.e., $P_1(t=0)= P_2(t=0)=0$) but alternates in sign along $x_1$ with small polarization magnitudes ($|P_3|\sim 0.02$ $C/m^2$) and a small random noise ($\leqslant 0.001$ $C/m^2$). The resulting eigenstrain, $\varepsilon_{ij}^0(t=0)$, is small. If further considering the PTO/STO film to be coherently strained by the DSO substrate, the initial total strain distribution $\varepsilon_{ij}(t=0)$ can then be calculated analytically as follows. The in-plane components of $\varepsilon_{ij}(t=0)$ are fixed values, depending on the lattice mismatch between the paraelectric PTO (or STO) and the DSO. In PTO, $\varepsilon_{11}^{\mathrm{PTO}}(t=0)=\frac{a^{\mathrm{DSO}}-a^{\mathrm{PTO}}}{a^{\mathrm{ref}}}=-7.634\times10^{-4}$ and $\varepsilon_{22}^{\mathrm{PTO}}(t=0)=\frac{b^{\mathrm{DSO}}-a^{\mathrm{PTO}}}{a^{\mathrm{ref}}}=-2.036\times10^{-3}$. In STO, $\varepsilon_{11}^{\mathrm{STO}}(t=0)=\frac{a^{\mathrm{DSO}}-a^{\mathrm{STO}}}{a^{\mathrm{ref}}}=1.196\times10^{-2}$ and $\varepsilon_{22}^{\mathrm{STO}}(t=0)=\frac{b^{\mathrm{DSO}}-a^{\mathrm{STO}}}{a^{\mathrm{ref}}}=1.069\times10^{-2}$. Here, $a^{\mathrm{PTO}}$=3.955 Å and $a^{\mathrm{STO}}$=3.905 Å [29, 65] are the lattice parameters of the paraelectric PTO and STO, respectively. $a^{\mathrm{ref}}=\frac{1}{2}(a^{\mathrm{PTO}}+a^{\mathrm{STO}})$ is the reference in-plane lattice parameter of the PTO/STO film that takes an averaged value of $a^{\mathrm{PTO}}$ and $a^{\mathrm{STO}}$ herein but can vary with the extent of strain relaxation [66]. $a^{\mathrm{DSO}}$=3.952 Å and $b^{\mathrm{DSO}}$=3.947 Å are the anisotropic in-plane lattice parameters of the DSO $(110)_{\mathrm{O}}$ substrate, where the subscript ‘O’ indicates the orthorhombic indexing, along the $x_1$ and $x_2$ axes of PTO/STO, respectively [67]. Since the epitaxial growth of PTO and STO on an SRO layer on a DSO substrate introduces negligible in-plane shear deformation, we set $\varepsilon_{12}^{\mathrm{PTO}}(t=0)=0$ and $\varepsilon_{12}^{\mathrm{STO}}(t=0)=0$. The remaining components, $\varepsilon_{i3}(t=0)$, $i$= 1, 2, 3, are calculated based on $\sigma_{i3}(t=0)=0$, leading to $\varepsilon_{33}^{\mathrm{PTO}}(t=0)=-\frac{c_{12}^{\mathrm{PTO}}}{c_{11}^{\mathrm{PTO}}}[\varepsilon_{11}^{\mathrm{PTO}}(t=0)+\varepsilon_{22}^{\mathrm{PTO}}(t=0)]=1.273\times10^{-3}$ for PTO, $\varepsilon_{33}^{\mathrm{STO}}(t=0)=-\frac{c_{12}^{\mathrm{STO}}}{c_{11}^{\mathrm{STO}}}[\varepsilon_{11}^{\mathrm{STO}}(t=0)+\varepsilon_{22}^{\mathrm{STO}}(t=0)]=-7.249\times10^{-3}$ for STO, and $\varepsilon_{13}(t=0)=\varepsilon_{23}(t=0)$ for both the PTO and STO. $c_{11}^{\mathrm{PTO}}$, $c_{12}^{\mathrm{PTO}}$, $c_{11}^{\mathrm{STO}}$, and $c_{12}^{\mathrm{STO}}$ are the components of $c_{ijkl}$ tensor in Voigt notation for PTO and STO. These initial distributions of $P_i(t=0)$ and $\varepsilon_{ij}(t=0)$ are then utilized to calculate the initial distributions for the mechanical displacement $u_i(t=0)$ and stress $\sigma_{ij}(t=0)$, required for numerically solving the 3D elastodynamic equation [Eq. (4)]. Table 1 lists the material parameters used in the simulations. The temperature is set to 298 K in all simulations.

After obtaining the equilibrium polar vortex structure, a single-cycle THz electric-field pulse is applied to excite the coupled polarization and strain dynamics. This electric field is described by a Gaussian-windowed cosine waveform, $E_3^{\text{ext}}(t) = E_0 e^{-\frac{(t-t_0)^2}{2\tau^2}} \cos[\omega_0(t-t_0)]$, where $E_0$=$10^5$ V/m, $\tau$=0.4 ps, $t_0$=2 ps, and $\omega_0/2\pi$=0.5 THz. The polarization, time derivative of polarization (close to zero), mechanical displacement, and velocity fields of the equilibrium structure were used as the initial state for the excitation simulation, and the subsequent temporal evolution of the polarization and mechanical displacement fields after the THz excitation is recorded for analysis.

## 2.2. Calculation of the dispersion relation of the optical phonons

The dispersion relations of coupled acoustic and optical phonons can be derived by solving the coupled equations of motion for the polarization [Eq. (1)] and mechanical displacement [Eq. (4)], assuming linear perturbations with $P_i(x_i, t) = P_i^{\text{eq}} + \Delta P_i(x_i, t)$ and $u_i(x_i, t) = u_i^{\text{eq}}(x_i) + \Delta u_i(x_i, t)$, where $i$=1,2,3. The derivation in this section are based on a stress-free single-domain bulk ferroelectric crystal, in which $P_i^{\text{eq}}$ (= $P_i$ ($t$=0)) and the total strain $\varepsilon_{ij}^{\text{eq}}$ ((= $\varepsilon_i$ ($t$=0)) that corresponds to $u_i^{\text{eq}}(x_i)$) are both spatially uniform. In the absence of externally applied electric field and displacement-current-induced radiation electric field [68], we expand Eqs. (1,4) in terms of the linear perturbation terms $\Delta\mathbf{P}(x_i, t)$ and $\Delta\mathbf{u}(x_i, t)$,

$$\left(\mu\frac{\partial^2}{\partial t^2} + \gamma\frac{\partial}{\partial t} + \mathbf{K} + \mathbf{\Gamma} + \mathbf{\Delta}^{\text{d}}\right)\Delta\mathbf{P}(x_i, t) + \mathbf{LR}\Delta\mathbf{u}(x_i, t) = 0, \tag{5a}$$

$$\mathbf{\Gamma} = \begin{pmatrix} G_{11}\frac{\partial^2}{\partial x_1^2} + G_{44}(\frac{\partial^2}{\partial x_2^2} + \frac{\partial^2}{\partial x_3^2}) & (G_{12} + G_{44})\frac{\partial^2}{\partial x_1 \partial x_2} & (G_{12} + G_{44})\frac{\partial^2}{\partial x_1 \partial x_3} \\ (G_{12} + G_{44})\frac{\partial^2}{\partial x_1 \partial x_2} & G_{11}\frac{\partial^2}{\partial x_2^2} + G_{44}(\frac{\partial^2}{\partial x_1^2} + \frac{\partial^2}{\partial x_3^2}) & (G_{12} + G_{44})\frac{\partial^2}{\partial x_2 \partial x_3} \\ (G_{12} + G_{44})\frac{\partial^2}{\partial x_1 \partial x_3} & (G_{12} + G_{44})\frac{\partial^2}{\partial x_2 \partial x_3} & G_{11}\frac{\partial^2}{\partial x_3^2} + G_{44}(\frac{\partial^2}{\partial x_1^2} + \frac{\partial^2}{\partial x_2^2}) \end{pmatrix}, \tag{5b}$$

$$\rho\frac{\partial^2}{\partial t^2}\Delta\mathbf{u}(x_i, t) = \left(1 + \beta\frac{\partial}{\partial t}\right)\widehat{\mathbf{R}}\mathbf{c}\widetilde{\mathbf{R}}\mathbf{R}\Delta\mathbf{u}(x_i, t) - \left(1 + \beta\frac{\partial}{\partial t}\right)\widehat{\mathbf{R}}\mathbf{c}\widetilde{\mathbf{R}}\mathbf{Q}\widehat{\mathbf{P}}^{\text{eq}}\Delta\mathbf{P}(x_i, t), \tag{5c}$$

where the coefficient matrices $K_{ij}$=$\frac{\partial^2 f^{\text{CM}}}{\partial P_i \partial P_j}$ and $L_{ijk}$=$\frac{\partial^2 f^{\text{CM}}}{\partial P_i \partial \varepsilon_{jk}}$ are calculated using the values of $P_i^{\text{eq}}$ and $\varepsilon_{ij}^{\text{eq}}$. $\mathbf{c}$ is the elastic stiffness tensor under zero polarization, $\mathbf{Q}$ is the electrostrictive tensor, $\mathbf{\Delta}^{\text{d}}$ is a positive matrix that is related to the depolarization field $\mathbf{E}^{\text{d}}$ via $\mathbf{E}^{\text{d}} = -\mathbf{\Delta}^{\text{d}}\Delta\mathbf{P}(x_i, t)$. The depolarization field can be obtained by numerically solving the electrostatic equilibrium condition, i.e., $\nabla \cdot D_i$ = 0 [64]. Assuming the ferroelectric system is a single domain in equilibrium, $\mathbf{\Delta}^{\text{d}}$ can be written in analogy to the convention of writing the Born effective charge tensor in displacement-based lattice-dynamical notation [56, 57, 69, 70],

$$\Delta_{ij}^{\text{d}}(\mathbf{k}) = \frac{1}{\kappa_0}\frac{k_i k_j}{\mathbf{k}^{\text{T}}\boldsymbol{\kappa}_{\text{b}}\mathbf{k}}, \tag{6}$$

where $\mathbf{k}$ is the angular wavevector, $k_i$ with $i$=1, 2, 3 are the Cartesian components of the wavevector, and $\kappa_0$ is the vacuum dielectric permittivity. $\boldsymbol{\kappa}_{\text{b}}$ is the background permittivity tensor, which is set to an isotropic scalar quantity herein for simplicity. Note that $\mathbf{\Delta}^{\text{d}}$ depends only on the direction of $\mathbf{k}$. Accordingly, the depolarization field can be written as,

$$E_i^{\mathrm{d}} = -\left(\mathbf{\Delta}^{\mathrm{d}} \Delta \mathbf{P}\right)_i = -\sum_{j=1}^{3} \Delta_{ij}^{\mathrm{d}} \Delta P_j = -\frac{k_i(k_1 \Delta P_1 + k_2 \Delta P_2 + k_3 \Delta P_3)}{\kappa_0 \mathbf{k}^{\mathrm{T}} \boldsymbol{\kappa}_b \mathbf{k}}. \tag{7}$$

For a transverse optical (TO) phonon mode, $\Delta\mathbf{P}$ is perpendicular to $\mathbf{k}$, with $k_i \Delta P_i = 0$, thus $E_i^{\mathrm{d}} = 0$. For a longitudinal optical (LO) phonon, $\Delta\mathbf{P}$ is parallel or antiparallel to $\mathbf{k}$, with $k_i \Delta P_i \neq 0$, hence $E_i^{\mathrm{d}} \neq 0$. Such a non-zero depolarization field in turn gives rise to the LO-TO splitting commonly observed in the dispersion relation of optical phonons [56, 57].

Detailed expressions of the coefficient matrices ($\mathbf{K}$ and $\mathbf{L}$), the operator matrices ($\mathbf{R}$, $\widehat{\mathbf{R}}$, and $\widetilde{\mathbf{R}}$), and the $\widehat{\mathbf{P}}^{\mathrm{eq}}$ matrix are provided in [46]. Plugging the plane-wave solution for the dynamical polarization and the mechanical displacement, $\Delta\mathbf{u}(x_i, t) = \Delta\mathbf{u}^{\mathbf{0}} e^{\mathbf{i}(k_i x_i - \omega t)}$ and $\Delta\mathbf{P}(x_i, t) = \Delta\mathbf{P}^0 e^{\mathbf{i}(k_i x_i - \omega t)}$, into Eq. (5c) yields,

$$\rho\omega^2 = -(1 - \mathbf{i}\beta\omega)\widehat{\mathbf{R}}(\mathbf{k})\mathbf{c}^{\mathrm{eff}}(\mathbf{k}, \omega)\mathbf{R}(\mathbf{k}), \tag{8}$$

where $\mathbf{c}^{\mathrm{eff}}(\mathbf{k}, \omega)$ is a wavevector- and frequency-dependent effective elastic stiffness tensor that is typically smaller than the zero-polarization elastic stiffness matrix $\mathbf{c}$ due to the piezoelectric coupling between acoustic and optical phonons. $\mathbf{c}^{\mathrm{eff}}(\mathbf{k}, \omega)$ is given by,

$$\mathbf{c}^{\mathrm{eff}}(\mathbf{k}, \omega) = \mathbf{c}\widetilde{\mathbf{R}}\left(\mathbf{Q}\widehat{\mathbf{P}}^{\mathrm{eq}}\left(-\mu\omega^2 - \mathbf{i}\gamma\omega + \mathbf{K} + \mathbf{\Gamma}(\mathbf{k})\right)^{-1}\mathbf{L} + \mathbf{I}\right), \tag{9}$$

where $\mathbf{I}$ is the identity matrix.

The frequency-wavevector ($\omega$-$\mathbf{k}$) dispersion relation of the optical and acoustic phonons can be computed for any given $k$-path. As an illustrative example, we consider a path along the $k_1$ direction from $q_0$=(0,0,0) to $q_1$=($\pi/a$,0,0). Discrete wavenumbers are employed with a simulation cell size $a$=0.4 nm. This treatment is reasonable because both $P_i$ and $u_i$ are inherently discrete quantities. Therefore, the plane-wave solutions of $\Delta P_i$ and $\Delta u_i$ are written as $\Delta\mathbf{P}(x_1 = na, t) = \Delta\mathbf{P}^0 e^{\mathbf{i}(k_1 na - \omega t)} \equiv \Delta\mathbf{P}_n$ and $\Delta\mathbf{u}(x_1 = na, t) = \Delta\mathbf{u}^0 e^{\mathbf{i}(k_1 na - \omega t)} \equiv \Delta\mathbf{u}_n$, where $n \in \mathbb{Z}$ is an integer. The second-order spatial derivatives in Eq. (5b) are then evaluated using the central finite-difference method. Plugging $\Delta\mathbf{P}_n$ and $\Delta\mathbf{u}_n$ into Eqs. (5a,c) and ignoring the damping coefficients $\gamma$ and $\beta$, Eqs. (5a,c) can be rewritten in matrix form,

$$\mathbf{A}\begin{pmatrix} \Delta\mathbf{P}_n \\ \Delta\mathbf{P}_n \end{pmatrix} = \begin{pmatrix} -\mu\omega^2 + \mathbf{K} + \mathbf{\Gamma}(k_1) + \mathbf{\Delta}_{\mathrm{d}} & \mathbf{L}\mathbf{R}(k_1) \\ \widehat{\mathbf{R}}(k_1)\mathbf{C}\widetilde{\mathbf{R}}\mathbf{Q}\widehat{\mathbf{P}}^{\mathrm{eq}} & -\rho\omega^2 - \widehat{\mathbf{R}}(k_1)\mathbf{C}\widetilde{\mathbf{R}}\mathbf{R}(k_1) \end{pmatrix} \cdot \begin{pmatrix} \Delta\mathbf{P}_n \\ \Delta\mathbf{u}_n \end{pmatrix} = 0, \tag{10}$$

where the wavevector-dependent matrix $\mathbf{\Gamma}(k_1)$ is given by,

$$\mathbf{\Gamma}(k_1) = \begin{pmatrix} G_{11}\hat{k}_1^2 & 0 & 0 \\ 0 & G_{44}\hat{k}_1^2 & 0 \\ 0 & 0 & G_{44}\hat{k}_1^2 \end{pmatrix}, \tag{11}$$

where $\hat{k}_i = \sqrt{\frac{2 - 2\cos(k_i a)}{a^2}}$ with $i$=1, 2, 3. For a single-domain bulk ferroelectric crystal, the depolarization matrix $\mathbf{\Delta}^{\mathrm{d}}$ is a diagonal matrix and its only nonzero component is $\Delta_{11}^{\mathrm{d}} = 1/(\kappa_0 \kappa_{\mathrm{b}})$.

The frequency-wavenumber ($\omega$-$k_1$) dispersion relation of the total 6 branches (3 optical and 3 acoustic) of these polarization waves (optical phonons) and acoustic waves (acoustic phonons) in a single-domain ferroelectric system can be obtained by diagonalizing the matrix $\mathbf{A}$. The projection weights of the dynamical components ($\Delta P_1^0$, $\Delta P_2^0$, $\Delta P_3^0$, $\Delta u_1^0$, $\Delta u_2^0$, $\Delta u_3^0$) for a particular eigenmode can be calculated by normalizing the corresponding eigenvector after multiplying by a dimensionless factor ($\mu, \mu, \mu, \rho, \rho, \rho$). If neglecting the piezoelectric coupling to the acoustic phonons, Eq. (10) can be simplified into,

$$\begin{pmatrix} -\mu\omega^2 + K_{11} + G_{11}\hat{k}_1^2 + \frac{1}{\varepsilon_0 \kappa_{\mathrm{b}}} & 0 & 0 \\ 0 & -\mu\omega^2 + G_{44}\hat{k}_1^2 + K_{22} & 0 \\ 0 & 0 & -\mu\omega^2 + G_{44}\hat{k}_1^2 + K_{33} \end{pmatrix} \cdot \begin{pmatrix} \Delta P_1 \\ \Delta P_2 \\ \Delta P_3 \end{pmatrix} = 0. \tag{12}$$

For a ferroelectric PTO with a spontaneous polarization along $x_3$, $K_{11} = K_{22}$. Equation (12) allows for obtaining the dispersion relation of $\Delta P_1(\hat{k}_1, \omega_{\mathrm{LO,E}})$, $\Delta P_2(\hat{k}_1, \omega_{\mathrm{LO,E}})$, and $\Delta P_3(\hat{k}_1, \omega_{\mathrm{TO,A_1}})$, which correspond to a LO E-mode, TO E-mode, and TO $A_1$-mode, respectively, yielding,

$$\omega_{\mathrm{LO},E} = \sqrt{\frac{K_{11}}{\mu} + \frac{G_{11}}{\mu}\hat{k}_1^2 + \frac{1}{\mu\kappa_0\kappa_{\mathrm{b}}}}. \tag{13a}$$

$$\omega_{\mathrm{TO},E} = \sqrt{\frac{K_{22}}{\mu} + \frac{G_{44}}{\mu}\hat{k}_1^2}. \tag{13b}$$

$$\omega_{\mathrm{TO},A_1} = \sqrt{\frac{K_{33}}{\mu} + \frac{G_{44}}{\mu}\hat{k}_1^2}. \tag{13c}$$

At $k_1 \to 0$, the resonant frequencies of the LO E-mode and the TO E-mode satisfy the relation $\omega_{\mathrm{LO},E}^2 = \omega_{\mathrm{TO},E}^2 + \frac{1}{\mu\kappa_0\kappa_{\mathrm{b}}}$, which describes the LO-TO splitting.

## 2.3. Calculation of X-ray diffraction pattern

The dynamical phase-field simulation results include the spatiotemporal evolution of lattice polarization $\mathbf{P}(\mathbf{r}, t)$ and mechanical displacement $\mathbf{u}(\mathbf{r}, t)$ for each simulation cell, which has dimensions of 0.4 nm × 0.4 nm × 0.4 nm, close to the unit cell size of PTO and STO. Using $\mathbf{P}(\mathbf{r}, t)$ and $\mathbf{u}(\mathbf{r}, t)$, the time-dependent X-ray diffraction pattern can be calculated via [28, 29, 39, 61, 71],

$$I(\mathbf{q}, t) \propto |F(\mathbf{q}, t)|^2, \tag{14}$$

$$F(\mathbf{q}, t) = \sum_{m,n} f_n e^{-i\mathbf{q}\cdot\mathbf{R}_{m,n}(t)}, \tag{15}$$

where $I$ is the scattering intensity, $F$ is the structure factor, and $\mathbf{q}$ is the wavevector difference between incident and scattered X rays. $f_n$ is the atomic scattering factor for the $n$-th atom. $\mathbf{R}_{m,n}$ is the position vector of the $n$-th atom in the $m$-th simulation cell, given by,

$$\mathbf{R}_{m,n}(t) = \mathbf{R}_m + \Delta\mathbf{R}_n + \mathbf{U}_{m,n}(\mathbf{r}, t), \tag{16}$$

where $\mathbf{R}_m$ is the position vector of the $m$-th simulation cell, $\Delta\mathbf{R}_n$ is the relative position of the $n$-th atom within an undeformed simulation cell (i.e., the ideal atomic positions of the cubic-phase PTO and STO), and $\mathbf{U}_{m,n}$ is the inhomogeneous mechanical displacement of the $n$-th atom in the $m$-th simulation cell, which is expanded as,

$$\mathbf{U}_{m,n}(\mathbf{r}, t) = \mathbf{u}_m(\mathbf{r}, t) + \mathbf{b}_{n,m}\mathbf{P}_m(\mathbf{r}, t), \tag{17}$$

where $\mathbf{u}_m(\mathbf{r}, t)$ and $\mathbf{P}_m(\mathbf{r}, t)$ are the outputs of the dynamical phase-field simulations in the *m*-th simulation unit cell. $\mathbf{b}_{n,m}$ is the tensor that quantifies the effect of the lattice polarization, $\mathbf{P}_m(\mathbf{r}, t)$, on the relative position of the *n*-th atom within the *m*-th unit cell. $\mathbf{b}_{n,m}$ can be extracted from existing material databases for crystal structure properties or from soft-mode eigenvectors determined by atomistic calculations [39, 61]. The selected values of $f_n$ and $b_n$ for PTO and STO are also provided in Table 1; the polarization-to-displacement coefficients are adopted from the supplementary parameter table of [28]. By performing Fourier analysis or continuous wavelet transform (CWT) analysis on the computed time-dependent X-ray scattering intensity $I(\mathbf{q}, t)$, one can obtain the frequency-dependent X-ray intensity distribution $\tilde{I}(\mathbf{q}, \omega)$. The time-dependent X-ray scattering calculations are accelerated using CuPy’s CUDA backend, with graphics processing unit (GPU) parallelization across reciprocal-space points.

## 3. Results and Discussion

Recent works have shown that the magnitude of the gradient energy coefficient critically influences the dispersion relation of the ferroelectric soft mode [46, 47], motivating an explicit comparison of isotropic and anisotropic gradient tensors. Here, before studying the effects of anisotropic gradient energy coefficients on the collective dynamics of topological polar textures in a PTO/STO superlattice, as an illustrative example, we first analytically compute the dispersion relations of optical phonons under isotropic and anisotropic gradient energy coefficients in a single-domain bulk tetragonal PTO crystal using the methods in Sec. 2.2. Unless otherwise specified, the material parameters of PTO used for calculation are listed in Table 1.

Figure 1(a) shows the 2 THz, 4 THz, and 6 THz isosurfaces of the resonant frequencies of optical phonon modes in the 3D wavevector space calculated using the isotropic gradient coefficients, e.g., $G_{11}=-G_{12}=G_{44}=G_0=1.038 \times 10^{-10}$ $C^{-2}$ $m^4$ N. The high-symmetry $k$ points of the tetragonal 3D Brillouin zone, including $\Gamma$=(0, 0, 0), X=($\pi/a$, 0, 0), M=($\pi/a$, $\pi/a$, 0), Z=(0, 0, $\pi/a$), R=($\pi/a$, 0, $\pi/a$), and A=($\pi/a$, $\pi/a$, $\pi/a$), are also indicated. Figure 1(b) shows the dispersion curves along the $k$-path of $\Gamma$-X-M-$\Gamma$-Z-R-A-Z, which can adequately represent the perturbation dynamics of lattice polarization in a tetragonal PTO. The curves are colored based on the weighted projections of the dynamical components ($\Delta P_1$, $\Delta P_2$, and $\Delta P_3$) of the optical phonon modes, where the subscript ‘3’ indicates the tetragonal polar axis. For the $\Delta P_3$ contribution denoted in blue, the lattice polarization oscillates strictly along the polar axis, which is denoted as the $A_1$ mode [72, 73]. The $\Delta P_1$ and $\Delta P_2$ contributions both describe lattice polarization oscillations perpendicular to the polar axis, denoted as the E-mode [72, 73]. Depending on the specific segment of the $k$-path, the $A_1$ optical mode can be either a transverse optical (TO) mode, e.g., $\Gamma$-X and $\Gamma$-M, or a longitudinal optical (LO) mode, such as $\Gamma$-Z. The isotropic gradient coefficient setting ensures that the dispersion relations have nearly identical curvatures along different directions in the 3D wavevector space for both the LO and TO modes. The depolarization field arising from the longitudinal polarization fluctuation described in Sec. 2.2 leads to a higher frequency of the LO mode than the TO modes for a given wavevector. For example, along $\Gamma$-X, the $\Delta P_1$, $\Delta P_2$, and $\Delta P_3$ oscillations contribute to the E(LO) mode, the E(TO) mode, and the $A_1$(TO) mode, respectively. The resonant frequencies of these three modes, which can be calculated via Eqs. (13a-c), are distinct near the $\Gamma$ point, resulting in three distinct optical phonon branches. However, along $\Gamma$-Z, the $\Delta P_1$ and $\Delta P_2$ oscillations are degenerate, both representing the E(TO) mode. The $\Delta P_3$ oscillation, which corresponds to the $A_1$(LO) mode, is separated from the two degenerate E(TO) branches.

The results calculated using the anisotropic gradient coefficients, $G_{11}=2G_0=2.076\times10^{-10}$ $C^{-2}$ $m^4$ N and $-G_{12}=G_{44}=G_0=1.038\times10^{-10}$ $C^{-2}$ $m^4$ N, are presented in Fig. 1(c,d). Figure 1(c) shows the isofrequency surfaces of the optical phonon modes in the 3D momentum space, at 2 THz, 4 THz, and 6 THz, denoted by red, green, and blue, respectively. Figure 1(d) presents the corresponding dispersion relation along the same $k$-path as in Fig. 1(c). For example, along the Γ-X path, the top branch of the E(LO) mode ($\Delta P_1$ oscillation) has greater curvature than the lower branches of the E(TO) mode ($\Delta P_2$ oscillation) and the $A_1$(TO) mode ($\Delta P_3$ oscillation). This is because $G_{11}=2G_{44}$, consistent with Eqs. (13a-c). Moreover, along Γ-Z, the upper $\Delta P_3$ branch (LO) has greater curvature than the two lower degenerate $\Delta P_1$ and $\Delta P_2$ branches (TO) due to the LO-TO splitting.

We now proceed to the PTO/STO superlattice. We first investigate the effect of gradient energy coefficients on the equilibrium polarization structure by DPFM simulations (see Sec. 2.1). Figure 2(a) shows the equilibrium polarization distribution of the PTO/STO superlattice using isotropic gradient coefficients, e.g., $G_{11}=-G_{12}=G_{44}=G_0=1.038\times10^{-10}$ $C^{-2}$ $m^4$ N. This choice has the same isotropic gradient-energy form as previous phase-field simulations of PTO/STO superlattices [7, 9, 19, 25–31, 34–36]. The centers of the polar vortices lie at the boundaries between neighboring red and blue domains and align in a zig-zag pattern along the $x_1$ axis within each PTO layer. The $P_2$ components are near zero. Figure 2(b) presents an enlarged view of the polar vortices, where the color bar denotes the $x_2$ component of the curl of the polarization vectors $\boldsymbol{\nabla}\times\mathbf{P}^{\mathrm{eq}}$. Such polar vortex arrays with a zig-zag distribution of vortex cores have been experimentally observed in the $(PTO)_{16}/(STO)_{16}$ superlattice film grown on a DSO substrate [25, 74].

The X-ray diffraction patterns calculated using the polarization structure in Fig. 2(a) are presented in Fig. 2(c). The left panel of Fig. 2(c) shows the reciprocal lattice points surrounding the (404) Bragg reflection peak at the center, where the distance between each main Bragg peak is approximately $1/a=2.5$ $nm^{-1}$, with $a=0.4$ nm being the unit cell size. The right panel of Fig. 2(c) is an enlarged view centered on the (404) reflection, showing the discrete superlattice satellite peaks (SL sat.) and the polar vortex satellite peaks (Vortex sat.) along the $k_3$ and $k_1$ axes, respectively. The vertical separations of the superlattice satellite peaks are approximately $1/L=0.078$ $nm^{-1}$, where $L=12.8$ nm corresponds to the periodicity of the PTO/STO superlattice (i.e., 32 unit cells, the combined thickness of one PTO layer and one STO layer). Interestingly, the horizontal separations of the vortex satellite peaks are also around 0.078 $nm^{-1}$, indicating a horizontal spacing of about 12.8 nm between vortex cores. This predicted value is consistent with real-space polarization distributions in Figs. 2(a-b), where the vortex spacing is measured by the distance between the cores of two vortices of the same chirality. Furthermore, the predicted 12.8 nm spacing is close to the 10~11 nm spacing measured experimentally for the $(PTO)_{16}/(STO)_{16}$ superlattice film grown on a DSO substrate [25, 74].

The simulations are further performed for the PTO/STO superlattice of the same layer thickness, periodicity, and substrate using anisotropic gradient energy coefficients, where $G_{11}$ is doubled ($=2G_0$) or tripled ($=3G_0$) but $G_{12}$ and $G_{44}$ remain unchanged. According to Eqs. (2-3), $G_{11}$ is associated with both $P_{1,1}$ and $P_{3,3}$, describing the spatial variation of $P_1$ along the $x_1$ axis, or the variation of $P_3$ along $x_3$. Therefore, varying $G_{11}$ should allow tuning of both types of spatial variations that are directly relevant to a polar vortex where polarization rotation occurs within the $x_1$-$x_3$ plane. According to the simulation results, there are no notable changes in either the real-space equilibrium polarization distributions or the corresponding X-ray diffraction patterns when $G_{11}$ is doubled or tripled. Detailed examination of the line profiles of $P_1(x_1)$ and $P_3(x_3)$ along the green and orange dashed lines, shown in Fig. 2(e) and 2(f), respectively, indicates more diffuse polarization spatial profiles (wider transition regions) under larger $G_{11}$. This observation is consistent with previous indications that larger gradient energy coefficients increase the width of a 180° Ising-type ferroelectric domain wall [75, 76].

We then study the collective dynamics of the zig-zag polar vortices in the PTO/STO system by applying a single-cycle broadband THz pulse to the equilibrium polarization distribution shown in Fig. 2(a), and to the two additional equilibrium distributions (not shown) with doubled or tripled $G_{11}$. Figure 3(a) shows the waveform and frequency spectrum of the THz pulse. The dynamics of polar vortices can be evaluated by considering the temporal evolution of the intensity of the vortex satellite peak in the X-ray diffraction pattern [26, 28, 29]. We study the dynamics of the polar vortices by performing Fourier analysis of the time-dependent X-ray diffraction intensity at the (101)-satellite peak, as indicated by the yellow circle in Fig. 2(d). The three panels in Fig. 3(b) show the temporal evolution of the normalized X-ray intensity at the (101)-satellite peak for the three systems with varying $G_{11}$. Figure 3(c) shows the corresponding Fourier spectra. For the $G_{11}=G_0$ (isotropic) case, the dominant peak occurs at the temporal frequency of about 0.844 THz. As $G_{11}$ increases to $2G_0$ and $3G_0$, the dominant peak frequency decreases to 0.792 THz and 0.782 THz, respectively. In particular, the spectral features change significantly when the $G_0$ to $2G_0$ increase introduces strong anisotropy to the optical phonon dispersion relation (c.f., Fig. 1). By comparison, the subsequent $2G_0$ to $3G_0$ increase yields a smaller frequency shift and a less significant change in the overall spectral features.

To quantify the dynamical features of this collective mode, we reconstruct the spatiotemporal evolution of the dynamical components of the polarization vectors $\Delta\mathbf{P}$ via the inverse Fourier transform of the 0.844 THz peak. Figure 4(a) shows the results within the same spatial window as in Fig. 2(b) for the initial stage and half-period of an oscillation. As shown in Fig. 4(a) and more in Supplemental Video 1, the collective mode features a repeated reversal of dynamical polarization with a full period of $T=1/(0.844\ \text{THz})\approx 1.2$ ps occurring predominantly inside the polar vortex cores [c.f., Fig. 2(b)]. The localization observed here may be associated with the locally enhanced dielectric response of polar textures; related studies have reported negative capacitance in multidomain superlattices [77] and spatially resolved negative capacitance in polar vortices [78]. We hypothesize that such localized dynamical polarization reversal can accumulate a significant amount of bulk polarization bound charges around the polar vortex cores, which will then produce strong depolarization fields that are antiparallel to $\Delta\mathbf{P}$.

To demonstrate the hypothesis, we calculate the depolarization field vectors $\Delta\mathbf{E}^{\text{d}}$ contributed by the reconstructed $\Delta\mathbf{P}$ through numerically solving the electrostatic equilibrium equation $\nabla \cdot \left(\varepsilon_0 \kappa_{\text{b}} \Delta\mathbf{E}^{\mathbf{d}} + \Delta\mathbf{P}\right) = 0$. Figure 4(b) shows the distributions of $\Delta\mathbf{E}^{\text{d}}$ corresponding to the reconstructed $\Delta\mathbf{P}$ in Fig. 4(a). At $t=\tau$ (initial stage), stronger depolarization fields emerge at each of the three polar vortex core regions, and they mostly point along $-x_3$ (opposite to $\Delta\mathbf{P}$). At $t=\tau+0.5T$ (half period), the orientations of $\Delta\mathbf{P}$ and $\Delta\mathbf{E}^{\text{d}}$ are opposite to those at $t=\tau$. This confirms that $\Delta\mathbf{E}^{\text{d}}$ can reduce the magnitude of $\Delta\mathbf{P}$, thus driving the system back to its initial equilibrium state.

We further plot the corresponding spatial distributions of the remaining effective electric fields, $\Delta\mathbf{E}^{\text{Landau}}$, $\Delta\mathbf{E}^{\text{elast}}$, and $\Delta\mathbf{E}^{\text{grad}}$, which arise from variations in the Landau, elastic, and gradient free energies and should all contribute to the total restoring force. As shown in Fig. 4(c), $\Delta\mathbf{E}^{\text{grad}}$ aligns largely antiparallel to, hence reducing the magnitude of $\Delta\mathbf{P}$. In contrast, both $\Delta\mathbf{E}^{\text{Landau}}$ and $\Delta\mathbf{E}^{\text{elast}}$ are mostly parallel to (thus amplifying) $\Delta\mathbf{P}$, as shown in Supplemental Fig. S1. Comparing Figs. 4(b-c), the $\Delta\mathbf{E}^{\text{grad}}$ are generally larger and more localized within the polar vortex core regions than $\Delta\mathbf{E}^{\text{d}}$, and therefore contribute more substantially to the overall restoring force. The combined effective electric fields are largely antiparallel to $\Delta\mathbf{P}$, as also shown in Fig. S1.

We proceed to investigate why increasing $G_{11}$ reduces the mode frequency. Figure 4(d) shows line profiles of the reconstructed $\Delta P_3$ along $x_1$ (top panel) and $x_3$ (bottom panel) for the cases of $G_{11}=G_0$, $G_{11}=2G_0$, and $G_{11}=3G_0$. Similar to the equilibrium line profiles of $P_1(x_1)$ and $P_3(x_3)$ shown in Figs. 2(e,f), increasing $G_{11}$ leads to a smaller spatial gradient of $|\partial(\Delta P_3)/\partial x_3|$, hence a more diffuse line profile of $\Delta P_3(x_3)$, as shown by the top panel of Fig. 4(d). At the same time, the $G_{11}$-induced reduction in $|\Delta P_3|$ reduces $|\partial(\Delta P_3)/\partial x_1|$, resulting in a more diffuse line profile of $\Delta P_3(x_1)$ as shown in the bottom panel of Fig. 4(d). Furthermore, the reduced $|\Delta P_3|$ lead to in a smaller out-of-plane dynamic depolarization field $|\Delta E_3^{\text{d}}|$ in the polar vortex core region as $G_{11}$ increases, as shown in Fig. 4(e). This trend is reasonable because $|\Delta E_3^{\text{d}}|$ approximately scales with $|\Delta P_3|$ [see Eq. (7)]. The smaller $|\Delta E_3^{d}|$ indicates a weaker restoring force, thus lowering the mode frequency.

If only considering $\Delta P_3$, which is the main component of polarization oscillation in the collective mode, the out-of-plane dynamic gradient electric field $\Delta E_3^{\text{grad}}$ can be expressed as,

$$\Delta E_3^{\text{grad}}(\Delta P_3) = G_{11}\frac{\partial^2 \Delta P_3}{\partial x_3^2} + G_{44}\frac{\partial^2 \Delta P_3}{\partial x_1^2}. \tag{18}$$

As shown in Fig. 4(d), in the regions surrounding the vortex core, e.g., 62 nm$<x_3<$64 nm, 66 nm$<x_3<$68 nm, 24 nm$<x_1<$25 nm, and 26 nm$<x_1<$27 nm, the curvatures of the $\Delta P_3(x_1)$ and $\Delta P_3(x_3)$ profiles are both positive, which give an overall positive $\Delta E_3^{\text{grad}}$, consistent with the distribution of $\Delta\mathbf{E}^{\text{grad}}$ at $t=\tau$ in Fig. 4(c). Inside the vortex cores, the curvatures of the $\Delta P_3(x_1)$ and $\Delta P_3(x_3)$ line profiles are both negative. Since $G_{11}$ and $G_{44}$ are both positive, $\Delta E_3^{\text{grad}}$ is negative. As $G_{11}$ increases from $G_0$ to $2G_0$ and $3G_0$, the curvatures of both $\Delta P_3(x_1)$ and $\Delta P_3(x_3)$ decrease in magnitude, as shown in Fig. 4(d). The overall result is a smaller-magnitude $\Delta E_3^{\text{grad}}$ at larger $G_{11}$, as shown in Fig. 4(f). Likewise, the smaller $|\Delta E_3^{\text{grad}}|$ indicates a weaker restoring force, thus reducing the mode frequency.

We also examined the variation of $\Delta E_3^{\text{Landau}}$ and $\Delta E_3^{\text{elast}}$ in the polar vortex core regions under different $G_{11}$. As mentioned above, both $\Delta E_3^{\text{Landau}}$ and $\Delta E_3^{\text{elast}}$ are positive for $\Delta P_3>0$. As $G_{11}$ increases, $\Delta E_3^{\text{Landau}}$ ($\approx -2\alpha_1\Delta P_3$ if omitting the higher-order terms) become less positive due to the reduced $\Delta P_3$, the variation of $\Delta E_3^{\text{elast}}$ is non-monotonic and negligible compared to the change in other effective fields (see Supplemental Fig. S2). This can be qualitatively understood by writing $\Delta E_3^{\text{elast}}$ as follows,

$$\begin{aligned}\Delta E_3^{\text{elast}}(\Delta P_3) = {}& 2\{[(c_{11} + c_{12})Q_{12} + c_{12}Q_{11}](\varepsilon_{11} + \varepsilon_{22}) + (c_{11}Q_{11} + 2c_{12}Q_{12})2\varepsilon_{33}\}\Delta P_3 \\ & -6[c_{11}(Q_{11}^2 + 2Q_{12}^2) + 2c_{12}(Q_{12}^2 + 2Q_{11}Q_{12})]{P_3^{\text{eq}}}^2\Delta P_3.\end{aligned} \tag{19}$$

The non-monotonic form of $\Delta E_3^{\text{elast}}$ shown in Eq. (19) result in a weak $\Delta P_3$ dependence. Since the combined effective field is always negative for $\Delta P_3>0$, as also shown in Supplemental Fig. S2, the less positive $\Delta E_3^{\text{Landau}}$ alone would result in an increase in mode frequency. Thus, the observed reduction in mode frequency at larger $G_{11}$ is mostly attributed to the less negative $\Delta E_3^{\text{d}}$ and $\Delta E_3^{\text{grad}}$.

## 4. Conclusions

We have shown that the intrinsically anisotropic gradient energy coefficients of ferroelectric perovskite oxides substantially influence the dynamics of the collective modes of topological polar structures in the ferroelectric/dielectric PTO/STO superlattice system, even though the equilibrium polarization distribution is comparably less sensitive to this anisotropy. This conclusion is supported by the fact that the frequency spectra of the simulated time-varying X-ray intensity data show distinct spectral features at larger/anisotropic gradient energy coefficients, but the simulated X-ray diffraction pattern of the equilibrium polarization distribution barely changes. Anisotropic soft-mode dispersion has been measured in BaTiO3 [53, 79], supporting the use of anisotropic gradient coefficients in phenomenological models [40]. Despite its significant influence on polarization dynamics, as we revealed in this study, previous dynamical phase-field simulations of PTO/STO superlattices [26–31] employ an isotropic gradient energy coefficient.

Specifically, we performed dynamical phase-field simulations of polar vortex formation in the PTO/STO superlattice system and identified relatively moderate effects of anisotropic gradient energy coefficients on the equilibrium polarization textures. We then simulated the ultrafast excitation of equilibrium topological polar structures using a single-cycle broadband THz pulse. Notably, using the same isotropic gradient-energy form as previous works [26–31], we discovered an emergent sub-THz collective mode, characterized by ultrafast (~1.2 ps) reversal of the dynamical polarization occurring predominantly in the polar vortex core regions. This collective mode is distinct from the previously discovered vortexon mode [26, 80]. We found that this emergent collective mode can still be identified from the frequency spectrum of the time-varying X-ray intensity of the polar vortex satellite peak, by doubling/tripling $G_{11}$ while keeping $G_{12}$ and $G_{44}$ unchanged, although the overall spectral features are substantially different under such anisotropic gradient energy coefficients. Furthermore, we demonstrate that the increased $G_{11}$ evidently softens the resonant frequency of this collective mode. Quantitative analyses of the individual restoring force components identify the large, highly localized effective field from the gradient energy density as a dominant contributor to the overall restoring force. Our findings therefore call for a careful determination of the full gradient energy coefficient tensor, which would be particularly necessary for performing dynamical phase-field simulations. One way to determine the gradient energy coefficient tensor is to compare the analytically calculated optical phonon dispersions in a single-domain ferroelectric system (Sec. 2.2) to inelastic neutron scattering data [40, 53, 79] or first-principles phonon calculations [44, 56, 57].

The predicted emergent collective mode can be experimentally validated using wavevector-resolved pump-probe X-ray diffraction [26, 29] on a PTO/STO superlattice sample with zigzag polar vortex cores (e.g., the samples reported in [25, 74]). Using the spatiotemporal distributions of the polarization and mechanical displacement vectors from dynamical phase-field simulations as input, we have performed time-resolved X-ray diffraction pattern calculation in the present work (Sec. 2.3). This computational capability will set the stage for the development of a fast, closed-loop simulation framework that allows autonomous, interactive, and inverse identification of the unknown or uncertain material parameters in complex oxide ferroelectrics and similar material systems based on automated, direct comparison to experimentally measured diffraction pattern, analogous to a recent study of integrating phase-field simulations and active learning to inversely identify the process parameters and concentration gradient energy coefficients in nanocomposite thin films [81]).

## Data accessibility

The raw digital data for all the figures contained in this publication will be made publicly available at [link] upon the publication of this manuscript. The GPU-accelerated X-ray diffraction pattern calculation code will be publicly available at [link] upon the publication of this manuscript.

## Authors’ contributions

J.-M.H. conceived and directed this study. J.W. performed the analytical calculations and dynamical phase-field simulations with input from Y.Z. J.W. developed GPU-accelerated codes for calculating X-ray diffraction patterns based on the source codes provided by P.G.E., incorporating feedback from P.G.E. J.W. also performed the X-ray diffraction pattern calculations. J.W. and J.-M.H. wrote the manuscript with input from P.G.E. All authors contributed to data analysis.

## Conflict of interest declaration

The authors declare no competing interests.

## Funding

This work is primarily supported by the National Science Foundation (NSF) supported Wisconsin MRSEC (DMR-230900). The sub-terahertz polarization dynamics in this work was partially supported by the Defense Advanced Research Projects Agency (DARPA) under Contract/Agreement No. HR0011269E205. The views, opinions, and/or findings expressed are those of the author(s) and should not be interpreted as representing the official views or policies of the Department of Defense or the U.S. Government. Distribution statement: Approved for public release; distribution is unlimited. P.G.E. was supported by the US Department of Energy Office of Basic Energy Sciences through grant no. DE-FG02-04ER46147. Dynamical phase-field simulations in this work are partially supported by NSF grant DMR-2237884 and were performed using Bridges at the Pittsburgh Supercomputing Center through allocation TG-DMR180076 from the Advanced Cyberinfrastructure Coordination Ecosystem: Services and Support (ACCESS) program, which is supported by NSF Grants No. 2138259, No. 2138286, No. 2138307, No. 2137603, and No. 2138296.

**Table 1.** Parameters for dynamic phase-field simulations and diffraction pattern calculation.

| Parameter | PTO | STO | SRO | DSO |
|---|---|---|---|---|
| $\alpha_1(\mathrm{T})\ (10^5\ \mathrm{C^{-2}m^2N})$ | $3.8(T-752)$ [82] | $405[\coth(\frac{54}{T})-\coth(\frac{54}{30})]$ [83] | / | / |
| $\alpha_{11}\ (10^8\ \mathrm{C^{-4}m^6N})$ | -0.73 [82] | 28.99 [83] | / | / |
| $\alpha_{12}\ (10^8\ \mathrm{C^{-4}m^6N})$ | 7.5 [82] | 77.66 [83] | / | / |
| $\alpha_{111}\ (10^8\ \mathrm{C^{-6}m^{10}N})$ | 2.6 [82] | 0 [83] | / | / |
| $\alpha_{112}\ (10^8\ \mathrm{C^{-6}\ m^{10}\ N})$ | 6.1 [82] | 0 [83] | / | / |
| $\alpha_{123}\ (10^8\ \mathrm{C^{-6}\ m^{10}\ N})$ | -37 [82] | 0 [83] | / | / |
| $Q_{11}\ (\mathrm{C^{-2}\ m^4})$ | 0.089 [82] | 0.0536 [83] | / | / |
| $Q_{12}\ (\mathrm{C^{-2}\ m^4})$ | -0.026 [82] | -0.0154 [83] | / | / |
| $Q_{44}\ (\mathrm{C^{-2}\ m^4})$ | 0.0675 [82] | 0.00472 [83] | / | / |
| $c_{11}\ (10^{11}\ \mathrm{m^{-2}\ N})$ | 1.746 [82] | 3.156 [82] | 1.07 [84] | 3.156 |
| $c_{12}\ (10^{11}\ \mathrm{m^{-2}\ N})$ | 0.7937 [82] | 1.01 [82] | 0.61 [84] | 1.01 |
| $c_{44}\ (10^{11}\ \mathrm{m^{-2}\ N})$ | 1.111 [82] | 1.19 [82] | 0.28 [84] | 1.19 |
| $\beta$ (s) | $6\times10^{-12}$ | $6\times10^{-12}$ | $6\times10^{-12}$ | $6\times10^{-12}$ |
| $\rho\ (\mathrm{kg/m^3})$ | 7520 | 4810 | 2700 | 4810 |
| $G_{11}\ (10^{-10}\ \mathrm{C^{-2}\ m^4\ N})$ | 1.038 [45] | 1.038 [45] | / | / |
| $\kappa_{\mathrm{b}}$ | 40 [29] | 40 [29] | $10^3$ | 40 |
| $\mu\ (\mathrm{J\ m\ s^2\ C^{-2}})$ | $6.27\times10^{-18}$ [26] | $22\times10^{-18}$ [85] | / | / |
| $\gamma\ (\Omega\ \mathrm{m})$ | $2.0\times10^{-7}$ [26] | | / | / |
| $b_{\mathrm{Pb}}/b_{\mathrm{Sr}}\ (\mathrm{C^{-1}m^3})$ | $1.01\times10^{-11}$ [28] | | | |
| $b_{\mathrm{Ti}}\ (\mathrm{C^{-1}m^3})$ | $-0.56\times10^{-11}$ [28] | | | |
| $b_{\mathrm{O}_{12}}\ (\mathrm{C^{-1}m^3})$ | $-3.66\times10^{-11}$ [28] | | | |
| $b_{\mathrm{O}_{13}}/b_{\mathrm{O}_{23}}\ (\mathrm{C^{-1}m^3})$ | $-3.15\times10^{-11}$ [28] | | | |
| $f_{\mathrm{Pb}}/f_{\mathrm{Sr}}$ (e/atom) | $77.50+6.10\mathbf{i}$ [86] | $37.34+1.33\mathbf{i}$ [86] | | |
| $f_{\mathrm{Ti}}$ (e/atom) | $22.38+1.35\mathbf{i}$ [86] | | | |
| $f_{\mathrm{O}}$ (e/atom) | $8.037+0.0226\mathbf{i}$ [86] | | | |

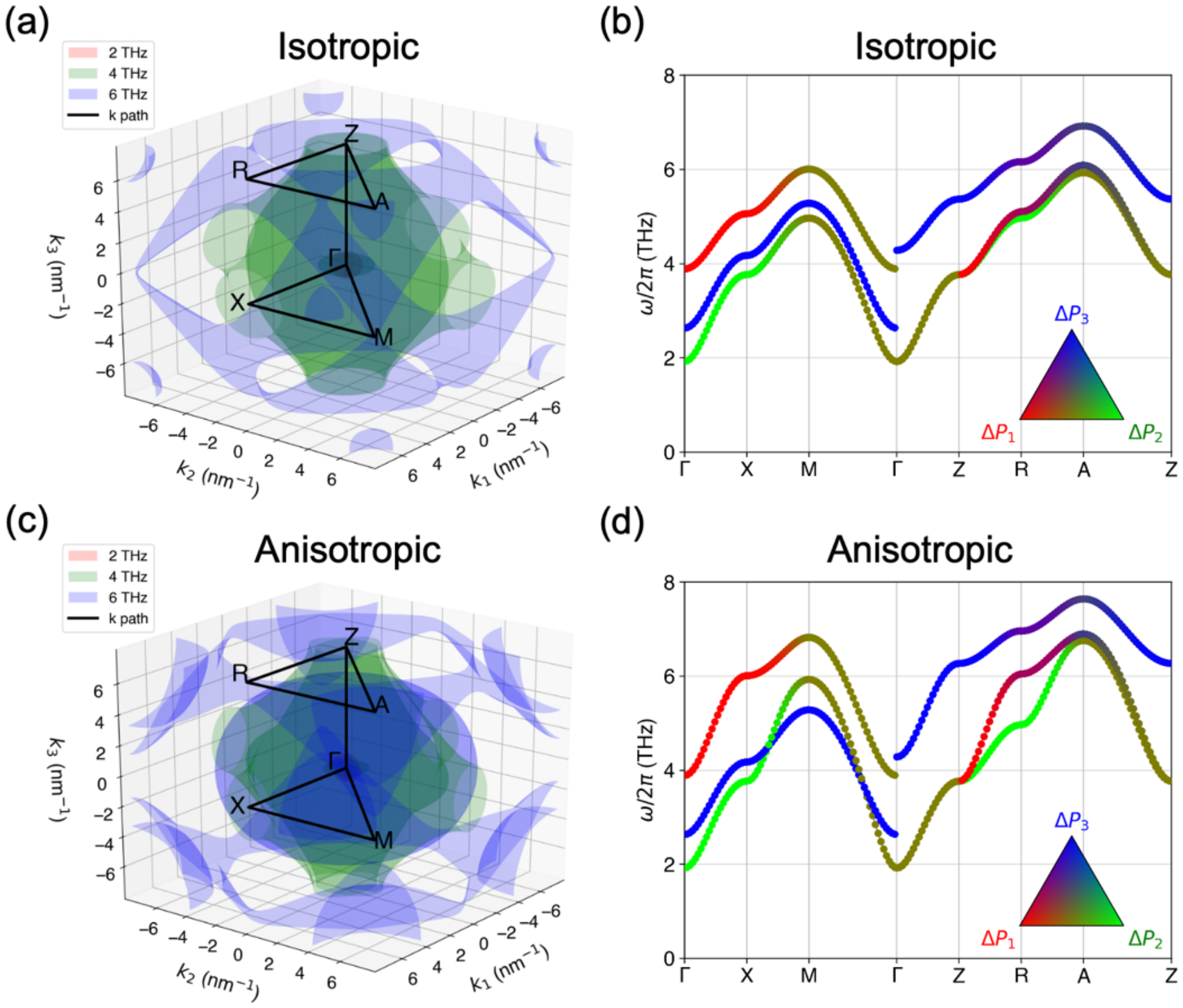

**Figure 1.** (**a**) Iso-frequency dispersion surfaces of a single-domain bulk ferroelectric PTO crystal in a 3D wavevector space calculated analytically using isotropic gradient energy coefficients. The solid black line indicates a path that connects the high-symmetry $k$-points in the 3D Brillouin zone, denoted as Γ, X, M, Z, R, and A. **(b)** The optical phonon dispersion relation of ferroelectric PTO along the high-symmetry $k$-path denoted in (a). **(c)** Iso-frequency dispersion surfaces and (**d**) optical phonon dispersion relation calculated similarly to (a,b), but using anisotropic gradient coefficients. Detailed parameter settings are discussed in the main text. The color bars in (b,d) denote the weights of the three components of polarization oscillation ($\Delta P_1$, $\Delta P_2$, and $\Delta P_3$).

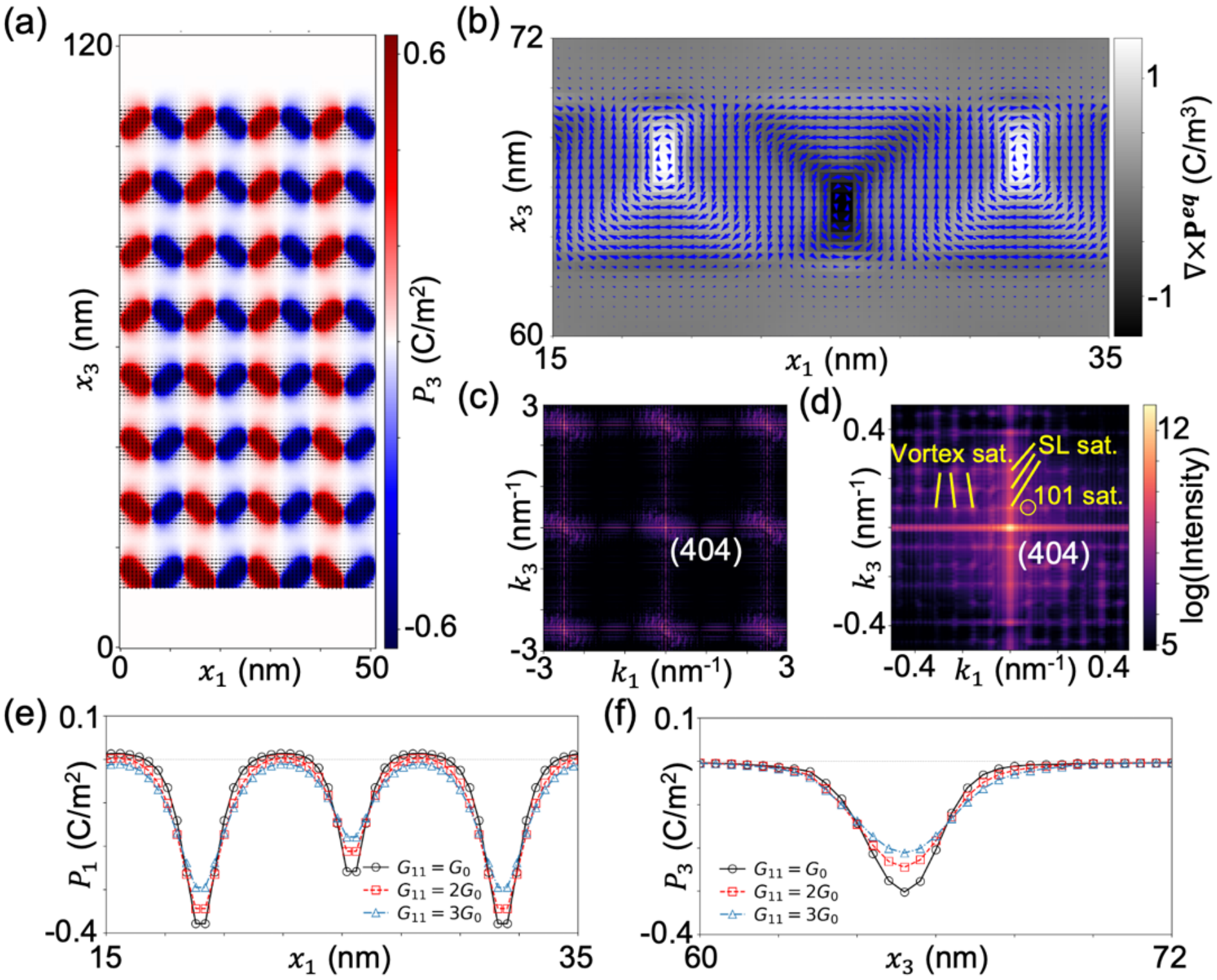

**Figure 2. (a)** Equilibrium polarization distribution in the $x_1$-$x_3$ plane of the PTO/STO superlattice, computed using isotropic gradient coefficients. The black arrows indicate the direction and magnitude (proportional to the arrow size) of the local polarization vectors. The color bar represents the magnitude of the $P_3$ component. **(b)** Zoom-in view of a local region in (a). The direction and magnitude of local polarization are now represented by blue arrows. The background color corresponds to the $x_2$ component of the curl of the polarization at equilibrium $\boldsymbol{\nabla} \times \mathbf{P}^{\boldsymbol{eq}}$. Calculated X-ray diffraction patterns for the polarization structure in (a), presented in the $k_2$=0 reciprocal plane, including (**c**) the reciprocal lattice points surrounding the (404) Bragg reflection peak (left) and (**d**) an enlarged view centered on the (404) reflection that contains the superlattice satellite peaks (SL sat.) and the polar vortex satellite peaks (Vortex sat.). Line profiles of **(e)** $P_1(x_1)$ at $x_3$=66 nm; and **(f)** $P_3(x_3)$ at $x_1$=25 nm extracted from the data in (b). In (e,f), the black circles ($G_{11}$=$G_0$) indicate that isotropic gradient coefficients are used in the simulations. The squares and triangles indicate simulation data points with larger $G_{11}$ but fixed $G_{44}$. The curves are eye guides.

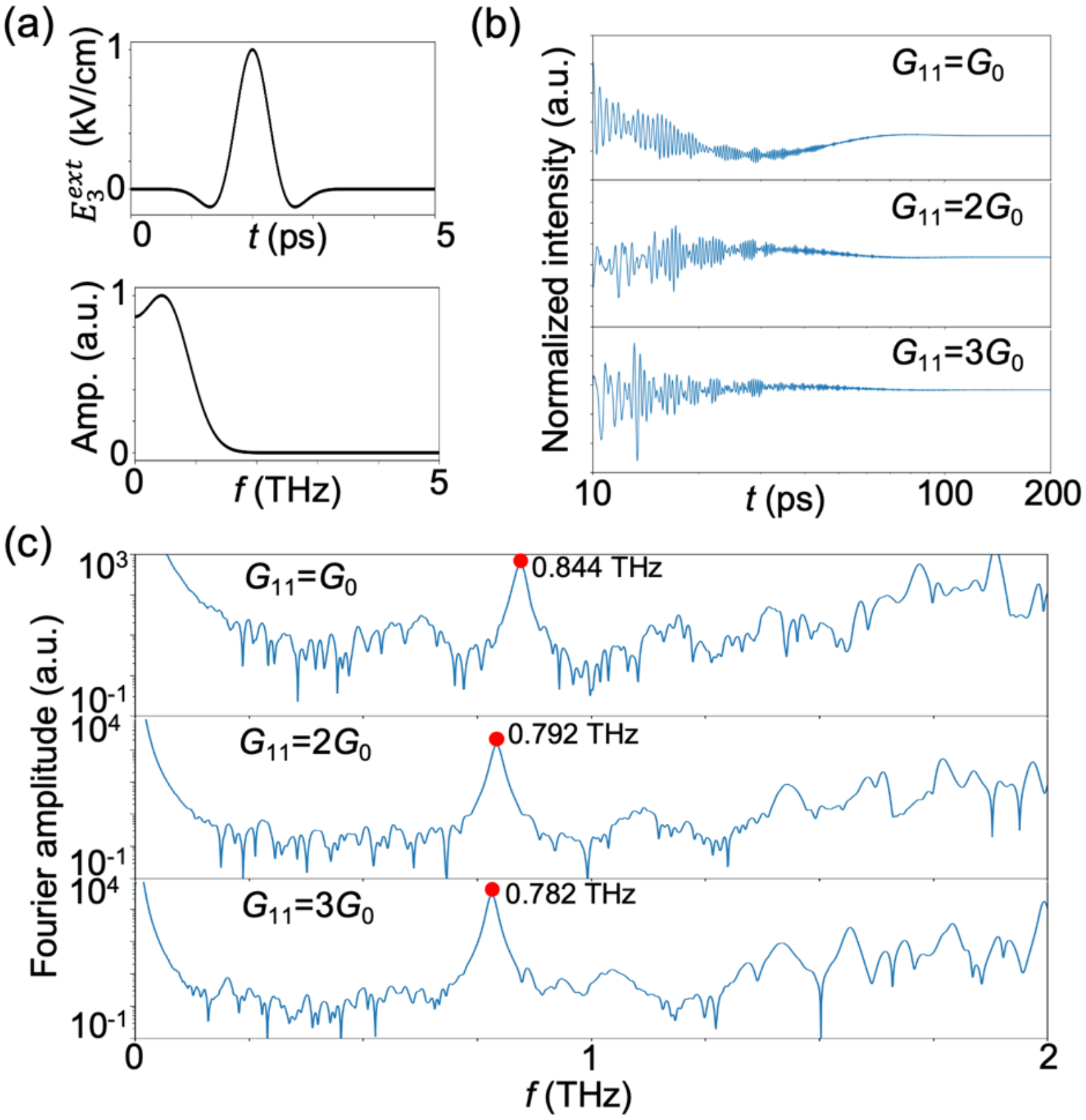

**Figure 3. (a)** Temporal profile (top) and the frequency spectrum (bottom) of the broadband single-cycle electric-field pulse $E_3^{\text{ext}}$ applied to the equilibrium polar vortices at $t$=0 ps. **(b)** Temporal evolution of the normalized X-ray intensity for $t$=10-200 ps at the (101) satellite peak of the (404) X-ray reflection. The satellite peak is indicated by the yellow circle in Fig. 2(d). The three panels, from top to bottom, correspond to the structures with isotropic coefficients, doubled $G_{11}$, and tripled $G_{11}$, respectively. **(c)** Frequency spectra calculated by performing a Fourier transform of the time-domain data in (b) for the period of $t$=20-200 ps after the THz excitation. To mitigate spectral leakage, Hann window is applied before the Fourier transform.

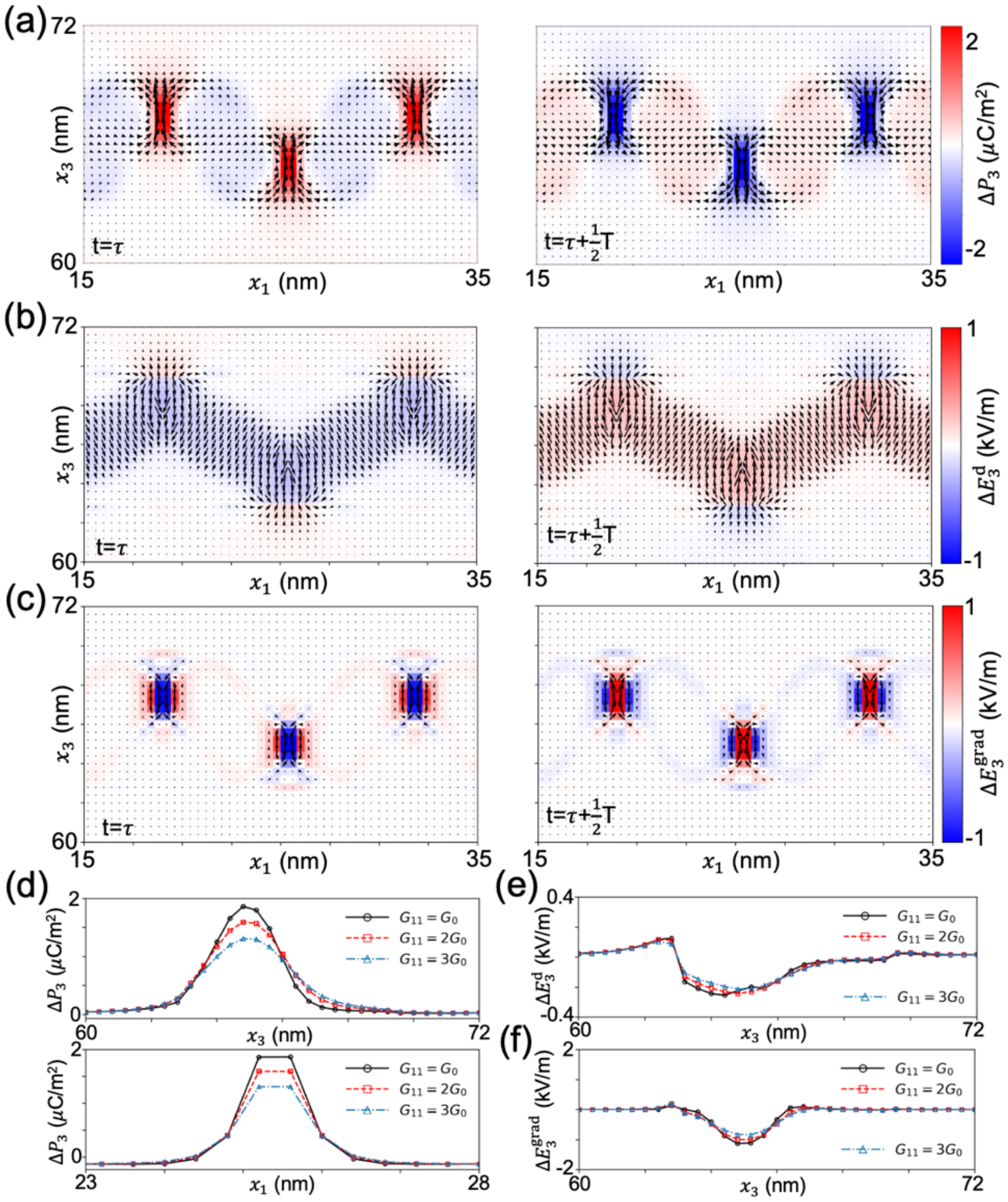

**Figure 4.** **(a)** Spatial distributions of local polarization vector $\Delta\mathbf{P}$ reconstructed via the inverse Fourier transform at 0.844 THz peak of the data in the top panel of Fig. 3(c), using a frequency window of ±0.05 THz, for the same region shown in Fig. 2(b) at the initial stage ($t=\tau=26.0$ ps) and one half ($t=\tau+\frac{1}{2}T=26.6$ ps) of a full oscillation period $T$. The color bar denotes the $\Delta P_3$ component. The distributions of $\Delta\mathbf{P}$ reconstructed for the 0.792 THz and 0.782 THz peaks in the middle and bottom panels of Fig. 3(c), respectively, are similar, using the same frequency window of ±0.05 THz for the same region. **(b)** Distributions of the depolarization field $\Delta\mathbf{E}^{\text{d}}$ calculated from the reconstructed $\Delta\mathbf{P}$ in (a). The color bar denotes the $\Delta E_3^{\text{d}}$ component. **(c)** Distributions of the gradient free energy effective field $\Delta\mathbf{E}^{\text{grad}}$ calculated from the reconstructed $\Delta\mathbf{P}$ in (a). The color bar denotes the $\Delta E_3^{\text{grad}}$ component. In both (b) and (c), the arrow size scales with the magnitude of the effective field. **(d)** Line profiles of the reconstructed (top) $\Delta P_3(x_3)$ at $x_1$=25 nm and (bottom) $\Delta P_3(x_1)$ at $x_3$=66 nm for the case of isotropic gradient energy coefficient ($G_{11}=G_0$). **(e)** Line profile of $\Delta E_3^{\text{d}}(x_3)$ at $x_1$=25 nm extracted from the data in the left panel of (b) for the case of isotropic gradient energy coefficient ($G_{11}=G_0$). **(f)** Line profile of $\Delta E_3^{\text{grad}}(x_3)$ at $x_1$=25 nm extracted from the data in the left panel of (c) for the case of isotropic gradient energy coefficient ($G_{11}=G_0$). In (d-f), the squares and triangles indicate simulation data points with larger $G_{11}$ but fixed $G_{44}$, extracted from the distributions of $\Delta\mathbf{P}$, $\Delta\mathbf{E}^{\text{d}}$, and $\Delta\mathbf{E}^{\text{grad}}$ obtained for these cases of anisotropic gradient energy coefficients. The curves are eye guides.

# Supplemental Materials

# Subterahertz collective dynamics of zigzag polar vortices simulated under isotropic and anisotropic gradient energy

Jiaxuan Wu, Yujie Zhu, Paul G. Evans, and Jia-Mian Hu[*]

*Department of Materials Science and Engineering, University of Wisconsin-Madison, Madison, WI, 53706, USA*

*E-mail: jhu238@wisc.edu

## Table of contents

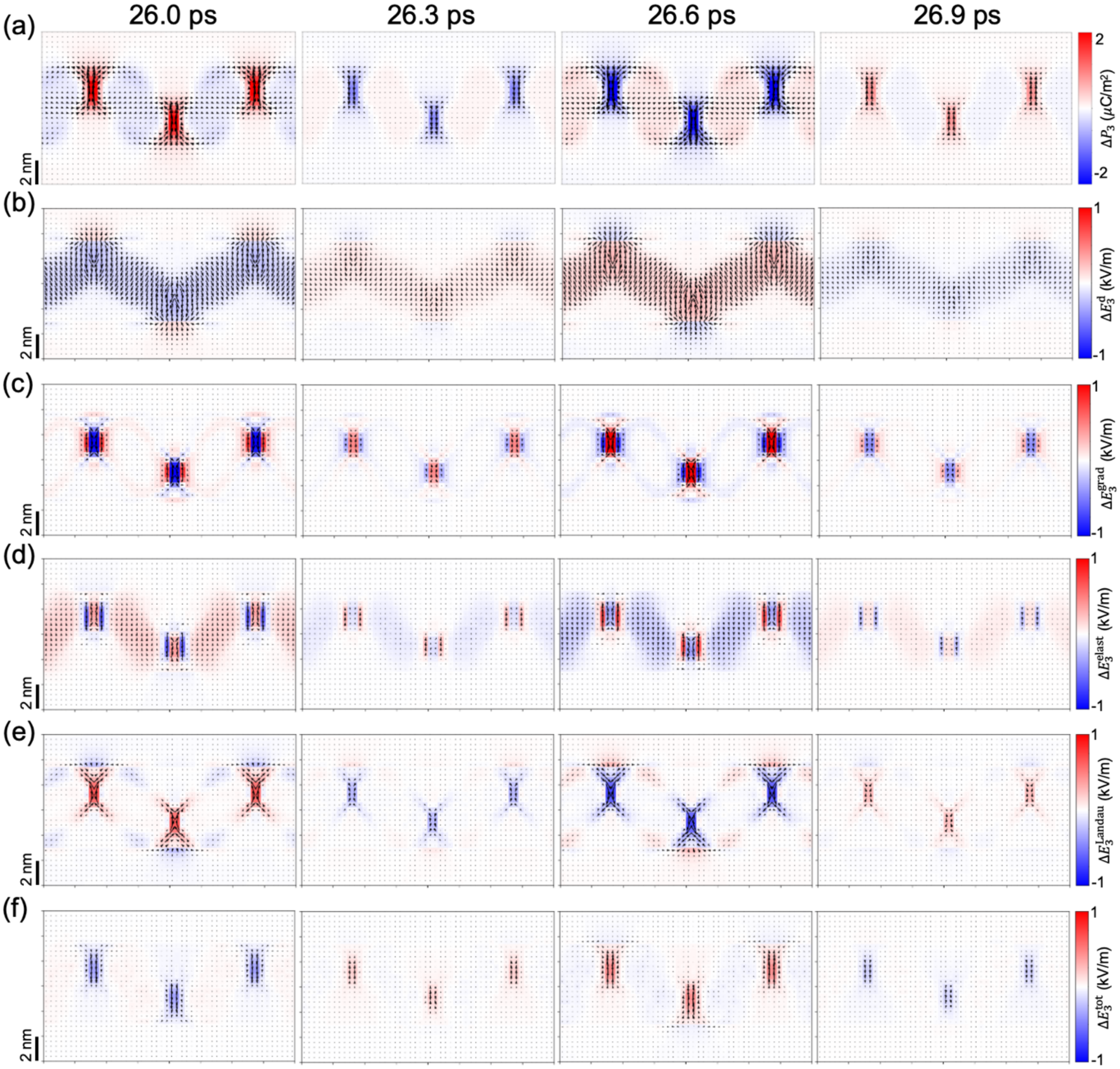

**Figure S1. (a)** Distributions of $\Delta\mathbf{P}$ reconstructed via the inverse Fourier transform at 0.844 THz peak of the data in the top panel of Fig. 3(c), using a frequency window of ±0.05 THz, for the same region shown in Fig. 2(b) at the initial stage ($t=\tau=26.0$ ps), one quarter ($t=\tau+\frac{1}{4}T=26.3$ ps), one half ($t=\tau+\frac{1}{2}T=26.6$ ps), and three quarters ($t=\tau+\frac{3}{4}T=26.0$ ps) of a full oscillation period $T$. Corresponding distributions of **(b)** $\Delta\mathbf{E}^{\mathrm{d}}$, **(c)** $\Delta\mathbf{E}^{\mathrm{grad}}$, **(d)** $\Delta\mathbf{E}^{\mathrm{elast}}$, (e) $\Delta\mathbf{E}^{\mathrm{Landau}}$, and **(f)** the total effective field vectors $\Delta\mathbf{E}^{\mathrm{tot}}=\Delta\mathbf{E}^{\mathrm{d}}+\Delta\mathbf{E}^{\mathrm{grad}}+\Delta\mathbf{E}^{\mathrm{elast}}+\Delta\mathbf{E}^{\mathrm{Landau}}$. In all panels, the color bar denotes the $x_3$ component of these effective electric fields, and the arrow size scales with the field magnitude.

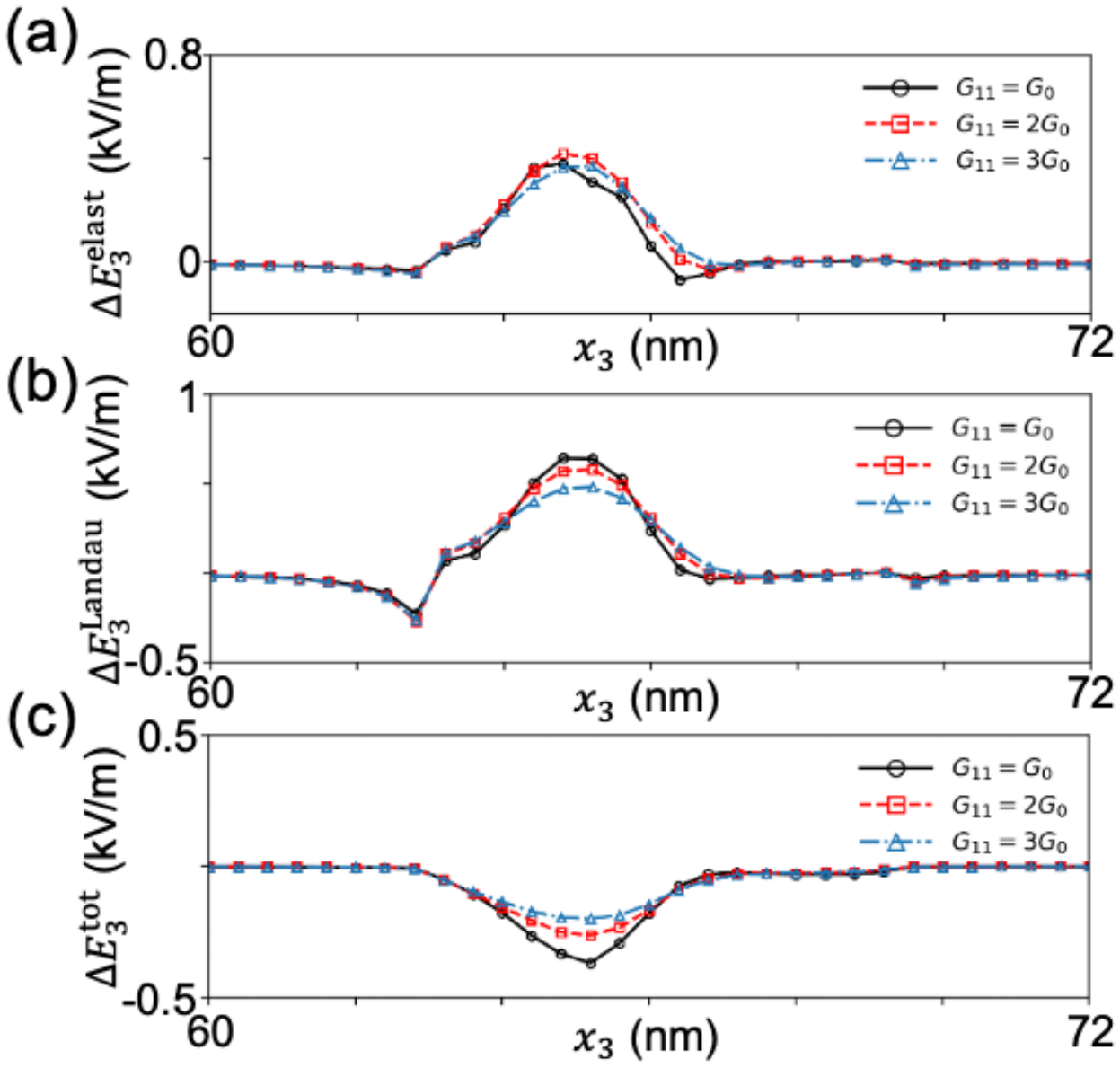

**Figure S2.** Line profiles of **(a)** $\Delta E_3^{\text{elast}}(x_3)$ at $x_1$=25 nm extracted from the data in the leftmost panel of Fig. S1(d); **(b)** $\Delta E_3^{\text{Landau}}(x_3)$ at $x_1$=25 nm extracted from the data in the leftmost panel of Fig. S1(e). **(c)** $\Delta E_3^{\text{tot}}(x_3)$ at $x_1$=25 nm extracted from the data in the leftmost panel of Fig. S1(f), for the case of isotropic gradient energy coefficient ($G_{11}$=$G_0$). In (a-c), the squares and triangles indicate simulation data points with larger $G_{11}$ but fixed $G_{44}$, extracted from the corresponding effective field distributions obtained for these cases of anisotropic gradient energy coefficients. The curves are eye guides.